\documentclass{article}

\usepackage[T1]{fontenc}
\usepackage{csquotes}
\usepackage{amsmath,amssymb,amsthm}
\usepackage{mathtools}
\usepackage{algorithm}
\usepackage[table]{xcolor}
\usepackage{array,booktabs}
\usepackage{algpseudocode}
\usepackage{tikz}
\usepackage{braket}
\usepackage{microtype}
\usepackage{xurl}
\usepackage{hyperref}
\usepackage{placeins}

\usetikzlibrary{shapes,arrows.meta,positioning,calc,intersections,shapes.geometric,
  fit,backgrounds,decorations.pathreplacing}

\newtheorem{definition}{Definition}

\newtheorem{theorem}{Theorem}
\newtheorem{proposition}{Proposition}

\usepackage{biblatex}
\graphicspath{ {./Images/} }
\newcommand{\bigO}[1]{\mathcal{O}\!\left(#1\right)}

\newcommand{\C}{\mathbb{C}}

\newcommand{\void}[1]{}

\definecolor{BEgen}{RGB}{214,244,214}   
\definecolor{BEmat}{RGB}{255,249,196}   
\definecolor{BEpad}{RGB}{255,230,179}   
\definecolor{BEunit}{RGB}{41,121,255}   
\definecolor{BEcoreA}{RGB}{255,153,51}  
\definecolor{BEcoreB}{RGB}{153,51,214}  

\tikzset{
  generaltensor/.style={
    draw=black!50, line width=0.6pt, circle, minimum width=10mm, fill=BEgen!85,
  },
  directedtensor/.style={
    draw=black!50, rounded rectangle, minimum width=20mm, minimum height=10mm,
    fill=BEgen!50!BEmat, inner sep=1pt
  },
  matrix/.style={
    draw=black!55, line width=0.6pt, rectangle, minimum width=20mm,
    minimum height=10mm, fill=BEmat, rounded corners=1pt
  },
  square_matrix/.style={draw=black!60, fill=BEpad},
  unitary/.style={draw=BEunit!60!black, fill=BEunit!12, regular polygon,
    regular polygon sides=3, minimum size=12mm, inner sep=1pt},
  isometry/.style={draw=BEunit!60!black, fill=BEunit!10, isosceles triangle,
    isosceles triangle apex angle=60, minimum size=12mm, inner sep=1pt, rotate=270},
  core_raw/.style={
    draw=black!50, rectangle, minimum width=20mm, minimum height=10mm, fill=BEmat,
    inner sep=1pt, path picture={
      \draw[black!20,very thin] (path picture bounding box.north west) -- (path picture bounding box.south east);
    }
  },
  core_mid/.style={draw=black!60, rectangle, minimum width=20mm, minimum height=10mm,
    fill=BEcoreA!18!BEunit!8, inner sep=1pt},
  core_nearunit/.style={draw=black!60, rectangle, minimum width=20mm, minimum height=10mm,
    fill=BEunit!14, inner sep=1pt},
  padfill/.style={draw=none, fill=BEpad},
  ancilla/.style={draw=black!50, fill=black!12, circle, minimum size=6pt},
  bundle/.style={line width=1.6pt, -Stealth, draw=black!75},
  thinleg/.style={-Stealth, thin, draw=black!75},
  dimleg/.style={-Stealth, thin, draw=black!75},
  small/.style={font=\footnotesize},
  core_unitary/.style={
    draw=BEunit!60!black, fill=BEunit!12, regular polygon, regular polygon sides=3,
    minimum size=14mm, inner sep=1pt, shape border rotate=45,
  },
  sw_active/.style={-Stealth, line width=1pt, black},
  sw_exhaust/.style={-Stealth, line width=0.9pt, gray!50},
  sw_und/.style={line width=0.8pt, gray!60},
  bond/.style={thin, draw=black!75},
  regbox/.style={draw=black!70, rounded corners=2pt, minimum width=22mm,
    minimum height=10mm, fill=BEgen!70, inner sep=2pt, font=\small},
  sigbox/.style={draw=BEunit!60!black, rounded corners=2pt, minimum width=22mm,
    minimum height=10mm, fill=BEunit!10, inner sep=2pt, font=\small},
  databox/.style={draw=BEcoreA!70!black, rounded corners=2pt, minimum width=22mm,
    minimum height=10mm, fill=BEcoreA!12, inner sep=2pt, font=\small},
  blknest/.style={draw=black!60, rectangle, minimum width=16mm, minimum height=16mm,
    fill=BEpad, inner sep=1pt},
  layerblock/.style={draw=black!70, rectangle, rounded corners=1pt,
    minimum width=16mm, minimum height=14mm, fill=BEmat, inner sep=1pt, font=\footnotesize},
  cascade/.style={draw=BEunit!60!black, rectangle, rounded corners=1pt,
    minimum width=14mm, minimum height=12mm, fill=BEunit!8, inner sep=1pt, font=\footnotesize},
}

\title{Free Word Sums of Block-Encoded Operators\\
One Functional Calculus for QSP, QEVT and QSVT}
\author{Sebastian Issel\\Fraunhofer Institute for Applied and Integrated Security (AISEC)\\Lichtenbergstra{\ss}e 11, 85748 Garching, Germany}
\date{30 November 2026}

\begin{document}
\maketitle

\begin{abstract}
We show that coherent black-box access to a tuple of operators composes into exactly one class of functions: finite sums over words,
\(F(A_1,\dots,A_m)=\sum_w M_w\,(A_{w_k}\cdots A_{w_1})\),
with arbitrary words, arbitrary matrix-valued coefficients, and no hypothesis of normality, commutation, or a shared basis.
Every dimensionally well-formed finite word sum is realized exactly, and every function the construction realizes exactly is such a sum; analytic functions are reached by truncation. The interface computes exactly that class.
Specialized, the construction reproduces the selector dimensions and post-selection weights of the established toolchains, and their query counts up to a constant factor---exactly in the univariate case: QSP, QEVT (quantum eigenvalue transformation), QSVT, and multivariable QSP arise as input fixings and word restrictions of the one interface, not as separate theories.
The organizing view is a direct-sum register, one lane per direct term: the lanes carry the data, so eigenvalue processing is the scalar \(1\times1\) case, singular values are the modulus terms reached by fixing patterns in the function, and block-valued terms are the generic case; schedule, query count, and post-selection weight are independent of the lane count.
Canonical-form compression removes the apparent price of generality, and the calculus is universal up to post-selection, reaching the power of \(\mathrm{PostBQP}=\mathrm{PP}\).

\end{abstract}

\section{Introduction}
\label{sec:intro}

Over the past decade the algorithmic core of quantum computing has condensed into a processing layer.
Quantum signal processing (QSP) transforms a scalar response by interleaving known rotations with accesses to the data~\cite{LowC19,LuLiuLin}.
Its matrix lift, quantum singular value transformation (QSVT), unified a large fraction of known quantum algorithms under one theorem~\cite{Gilyen2019,Martyn2021}; generalized QSP removed the residual restrictions on the achievable polynomial families~\cite{Motlagh_2024}, and multivariable QSP (M-QSP) extended the pattern to joint functions of several oracles~\cite{Rossi_2022}.
The shared core is unmistakable: alternate known unitaries with accesses to the data, and let the alternation process a scalar spectrum.

This paper takes that core to its natural endpoint.
Viewed from the data, the alternation computes a \emph{word sum}: known unitaries contribute coefficient structure, accesses contribute letters, and what survives is a matrix-valued polynomial in the accessed operators, multiplied in an arbitrary order.
The primary object is therefore not another spectral toolchain but the word sum itself,
\(
F(A_1,\dots,A_m)=\sum_w M_w\,(A_{w_k}\cdots A_{w_1}),
\)
with arbitrary words \(w\), matrix-valued coefficients \(M_w\), and no hypothesis of normality, commutation, or a shared basis.
Any tuple of operators whose dimensions contract along every word and at both boundaries is admissible; every multivariate matrix-valued polynomial in the class is realized exactly, and analytic functions are reached by polynomial truncation.
We take the class to be the ceiling in expressibility of coherent black-box processing of the arguments---supplied as tensor-network data, from which the controlled encodings the schedule needs are constructed; a bespoke circuit may save ancillas or improve the post-selection, but it cannot leave the class (Sec.~\ref{sec:universality}).
The vehicle is the \emph{functional block encoding}: a block encoding with argument slots, into which the block encodings of the data are filled (Sec.~\ref{sec:fbe}).
The realization is performed at the tensor-network level, and the tensor-network-to-block-encoding construction of Ref.~\cite{Issel2026TNBE} compiles it to the controlled block encoding that the quantum runtime applies; the schedule is classical, and the two costs do not compound (Sec.~\ref{sec:realization}).

The organizing view is the direct-sum register (Sec.~\ref{sec:lanes}).
The lift to free variables is what lets the calculus carry higher-dimensional data blocks: an operator presented to it rides a direct-sum register, one lane per direct term, its direct terms are fed into the functional matrix product operator (FMP) while the enumerating dimension is carried along in parallel, and the register threads all slots as an identity wire. One word sum then drives all lanes at a schedule, query count, and post-selection weight independent of the lane count, while only the dense storage of the loaded content grows with it; eigenvalue processing is the scalar \(1\times1\) case, singular values are the modulus terms fixed by patterns in the function, and block-valued terms the generic case.
Quantum parallelism is therefore a property of the direct-sum structure rather than an invoked resource, and generality is not paid for in tightness: canonical-form compression shrinks the selector dimensions to the structure actually requested, so the special-purpose constructions are recovered at exactly that size, and in the univariate case with their query counts (Sec.~\ref{sec:tightness}).

Our contributions are three.
\begin{itemize}
\item One interface for arbitrary free multivariate matrix-valued polynomials of block-encoded operators, realized exactly, with composition as slot filling and rectangular boundaries native (Secs.~\ref{sec:fbe} and~\ref{sec:realization}).
\item The direct-sum register view, unifying eigenvalue and singular-value processing as scalar-lane presentations of one lane-wise operation whose cost is independent of the lane count (Sec.~\ref{sec:lanes}), and recovering QSP, QEVT, QSVT, and M-QSP as input fixings and forced word patterns of that one interface---the QSVT alternation included, as the half-side alignment that exposes the singular values---with bulk data loading as the empty-domain case (Sec.~\ref{sec:special}).
\item Universality up to post-selection, reaching the power of \(\mathrm{PostBQP}=\mathrm{PP}\) (Sec.~\ref{sec:universality}), and tightness by canonical-form compression, which shrinks the selector dimensions and post-selection weights to the requested structure (Sec.~\ref{sec:tightness}).
\end{itemize}

A companion implementation realizes the calculus end to end and produces the numerical checks of Sec.~\ref{sec:lanes}; it is not publicly distributed, and every construction it exercises is specified in the text.

\section{Functional block encodings}
\label{sec:fbe}

The usual block encoding embeds a single operator as the corner of a unitary.
We generalize it to embed an \emph{operator-valued function} of zero or more argument operators, exposed through slots.
The constant encoding is the empty-domain case; it is the data kind.
This single generalization makes composition slot-filling, makes rectangular transforms native, and turns the spectral-transform frameworks into special cases of one interface.

\subsection{Definition}

\begin{definition}[Functional block encoding]
\label{def:fbe}
A \emph{functional block encoding} of a function \(F\) of \(m\) argument operators (matrix-valued, rectangular allowed in the output) with scale \(\alpha>0\) consists of a unitary \(U_{\mathrm{BE}}\) on a register \(\mathcal H_R\), partitioned into:
\begin{itemize}
  \item \(m\) \emph{argument slots} \(\mathrm{slot}_1,\dots,\mathrm{slot}_m\), each declaring a subregister of \(\mathcal H_R\) and the data dimension it accepts (rectangular allowed);
  \item an \emph{output} register of dimension \(\mathrm{out}\), where \(F\) is read off;
  \item a set of \emph{post-selected} registers, projected to a fixed state to recover \(F\);
  \item remaining \emph{ancilla}, returned to a fixed state by construction.
\end{itemize}
When the slots are filled with argument block encodings of operators \(A_1,\dots,A_m\) and the post-selected registers are projected, the output block realizes
\[
\frac{1}{\alpha}\,F(A_1,\dots,A_m)
\]
on the data, provided the dimensions contract: every word in \(F\)'s expansion is well-defined (consecutive factors match in the inner dimension) and the input and output boundaries agree with the slot and output dimensions.
Here \(\alpha\) is the scaling that recovers the encoded operator from the block encoding; it is inherited from the argument encodings and not generated by the realization itself.
The realization is a function of the spectral values of its arguments if and only if the arguments are spectrally aligned (Sec.~\ref{sec:alignment}); otherwise the output is an operator function of the tuple, still well-defined, but basis-dependent rather than spectral.
\end{definition}

Two kinds of non-output register are separated in the definition, and the difference is operational.
A post-selected register is measured and only the successful outcome is kept, so the encoding realizes \(F\) only on a branch, with the post-selection weight as the probability of that branch.
An ancilla register is uncomputed, so its fixed state holds on every run and costs no success probability.
The two are never interchangeable: moving a register from the ancilla set to the post-selected set changes the semantics from a guaranteed partial function to a probabilistic one.

The admissibility condition is purely dimensional: a word \(A_{w_k}\cdots A_{w_1}\) is well-defined exactly when each adjacent pair matches in the inner dimension, and the boundaries \(B_i\) (data \(\to\) state) and \(C\) (state \(\to\) data) must agree with the slot dimensions and the output register.
No normality, commutation, or shared basis is required---only that the dimensions contract.
Truncation can only relax these constraints: cutting the series drops words, so a tuple rejected by the full function may be admissible for a truncation that omits the offending word, never the reverse.

The semantics is layered.
The base layer is the word-sum calculus: the realization computes a sum over words in the argument operators, defined for any dimension-matching tuple, with the operators composing by application rather than by classical matrix product.
The spectral layer is the commutative specialization: the output is a function of the spectral values of the arguments if and only if the arguments are aligned, in which case the word sum block-diagonalizes to a direct sum over the spectral values (Sec.~\ref{sec:alignment}).
Spectral alignment is therefore the condition under which the functional calculus becomes basis-independent, not a precondition for the calculus to be defined.

\begin{definition}[Constant / data block encoding]
\label{def:data-be}
A functional block encoding with no argument slots (\(m=0\)) is a \emph{constant} (or \emph{data}) block encoding.
It embeds a single operator \(A\) and is the empty-domain case of Definition~\ref{def:fbe}; it is the usual block encoding of the data.
\end{definition}

A single data register may host several constant encodings that are block diagonal in a distinguished basis; a \emph{selector} picks the subspace on which a given encoding acts.
This is the mechanism by which a slot routes its argument into the chosen spectral block.

\subsection{Composition is slot-filling}

\begin{figure}[ht]
\centering
\begin{tikzpicture}[every node/.style={font=\footnotesize, inner sep=2pt}]
  \node[regbox, minimum width=46mm, minimum height=26mm] (F) at (0,0) {\(F(\cdot,\cdot)\)};
  \node[draw=BEcoreA!70!black, fill=BEcoreA!12, rounded corners=2pt,
        minimum width=8mm, minimum height=7mm] (s1) at ($(F.west)+(0.2,0.5)$) {\(\mathrm{slot}_1\)};
  \node[draw=BEcoreA!70!black, fill=BEcoreA!12, rounded corners=2pt,
        minimum width=8mm, minimum height=7mm] (s2) at ($(F.west)+(0.2,-0.6)$) {\(\mathrm{slot}_2\)};
  \draw[bundle] (F.east) -- ++(1.0,0) node[right] {output};
  \node[regbox, fill=BEunit!12, draw=BEunit!60!black, minimum width=12mm, minimum height=7mm] (G) at (-3.0,0.5) {\(G\)};
  \node[regbox, fill=BEunit!12, draw=BEunit!60!black, minimum width=12mm, minimum height=7mm] (H) at (-3.0,-0.6) {\(H\)};
  \draw[dimleg] (G.east) -- (s1.west);
  \draw[dimleg] (H.east) -- (s2.west);
  \node[small, below=1mm of F] {realizes \(F(G,H)/\alpha\) when the dimensions contract};
\end{tikzpicture}
\caption{Composition as slot-filling.
A functional block encoding \(F\) exposes its arguments as slots; filling them with encodings of \(G\) and \(H\) realizes the composite \(F(G,H)/\alpha\), rectangular boundaries allowed, provided the dimensions contract along every word and at the boundaries.}
\label{fig:slot-filling}
\end{figure}
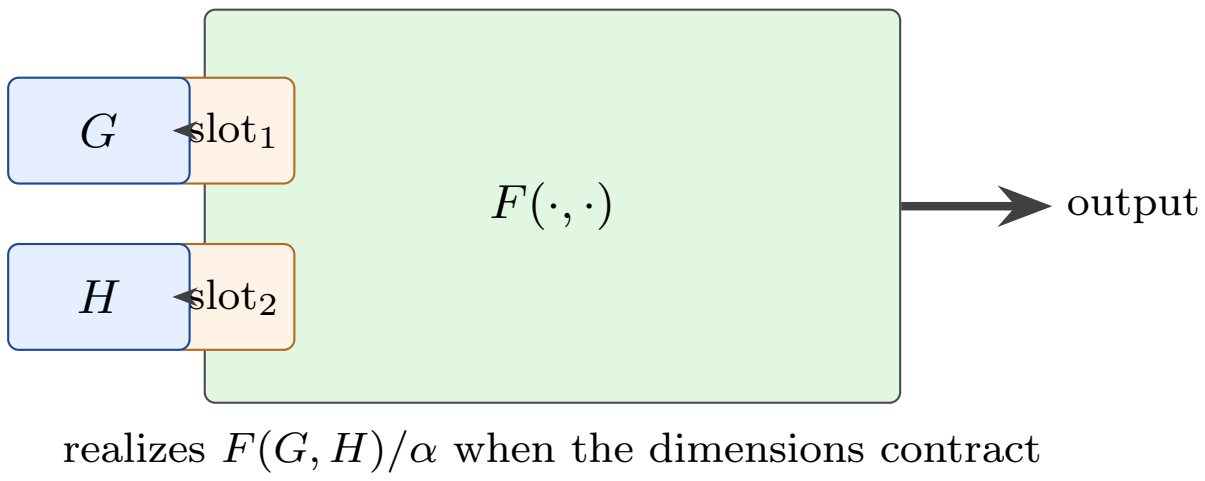

Because a functional block encoding exposes its arguments as slots, composition is slot-filling: plugging the output face of one functional block encoding into a slot of another realizes the composite function (Fig.~\ref{fig:slot-filling}).
Filling is valid when every word contracts and the boundaries agree; the result is rectangular whenever a boundary is.

A transform applies a function of an operator to data; an extraction pulls spectral information into a register.
The two are distinguished by the boundary geometry: a square boundary (input and output of the same dimension) is a transform, a rectangular boundary (partial isometry from data to a register, or back) is an extraction.
Both are native to the interface because slots and the output register carry independent dimensions.

\subsection{The circuit layer behind a slot}

For concreteness, a single slot is realized by a layer that couples a signal register \(\mathcal H_S\) and the data register \(\mathcal H_R\) only through \emph{cross selectors}: the block encoding is switched by a projector on the signal, and a signal unitary is switched by a projector on the data.
In residual form a layer reads
\[
L_j
=
\bigl(\mathbf 1+(R_j-\mathbf 1)\otimes\Gamma_{s,j}\bigr)
\bigl(\mathbf 1+\Gamma_{d,j}\otimes(B_j-\mathbf 1)\bigr),
\]
with \(R_j\) a signal unitary, \(B_j\in\{U_{\mathrm{BE}},U_{\mathrm{BE}}^\dagger\}\) a query, \(\Gamma_{d,j}\) a data selector on the signal, and \(\Gamma_{s,j}\) a signal selector on the data.
The selector pairs of QSP/QSVT (Sec.~\ref{sec:special}) are canonical choices of \((\Gamma_{d,j},\Gamma_{s,j})\).
This is the circuit realization of slot-filling at the gate level; the algebraic content of the framework does not depend on it.

\section{The realization pipeline}
\label{sec:realization}

Given a target function of the arguments, the pipeline produces a functional block encoding of it in three stages: a classical realization as a colligation, an embedding into an MPO (matrix product operator) over the block-encoding interface, and slot-filling with the argument operators.
The realization is classical and contractible; the block encodings hold the incontractible quantum data.
Every stage is performed at the tensor-network level: the colligation is embedded as an MPO, canonical-form compression and the post-selection projection act on that network, and the resulting network is then compiled to a controlled block encoding by the tensor-network-to-block-encoding construction of Ref.~\cite{Issel2026TNBE}. The exactness and cost statements of this section are therefore statements about the network; the compilation carries them to the circuit with the sweep's scale, frontier, and dilation costs. Control, where the schedule uses it, is part of that construction, not a separate oracle assumption.

\subsection{The colligation}

Let \(F(z_1,\dots,z_m)\) be an analytic, matrix-valued (rectangular allowed) function on the spectral domains.
It is realized as a colligation
\[
F(z_1,\dots,z_m)
=
D + C\,\bigl(I-\textstyle\sum_i z_i S_i\bigr)^{-1}\bigl(\textstyle\sum_i z_i B_i\bigr),
\]
with state-space matrices \(S_i\) (one per variable), input maps \(B_i\), output map \(C\), and direct term \(D\).
The construction is by realization theory on the coefficient Hankel (Ho--Kalman for the finite case), and falls into three strict regimes by what \(F\) is.

\begin{description}
\item[Polynomial \(F\), degree \(d\).]
The state is nilpotent (a shift realization); the word sum terminates, so a degree-\(d\) polynomial needs only a state of dimension \(d\), and the realization is finite and exact, with no error dependence.
\item[Rational \(p/q\), McMillan degree \(r\) \(\supset\) polynomial.]
The state is finite-dimensional but non-nilpotent; the resolvent \((I-\sum_i z_i S_i)^{-1}\) closes at a fixed point of McMillan degree \(\dim S=r\).
In the pipeline the series does not terminate, so it is cut to a finite partial sum (a polynomial of degree \(d\)); depth is the cut degree \(d\), controlled by the domain (loop-closure) condition \(\kappa=1/\min_\lambda|q(\lambda)|\)---which governs where the cut must live, not a closed-loop circuit primitive.
Polynomials are the nilpotent (terminating) special case where no cut is needed.
\item[Analytic, non-rational \(\supset\) rational.]
Infinite McMillan degree.
In the construction \(F\) is approximated directly by a Chebyshev expansion on the spectral domain---a polynomial of degree \(d\) meeting a tolerance \(\varepsilon\); the degree bound comes from the approximation tolerance, not from a realization rank.
Rational functions are the finite-McMillan special case.
\end{description}

The three regimes are the three behaviours of the resolvent's Neumann series
\(
(I-\sum_i z_i S_i)^{-1}=\sum_{k\ge 0}(\sum_i z_i S_i)^k
\): a nilpotent state terminates the series into an exact polynomial; a finite-dimensional non-nilpotent state closes it into a rational function, cut to a polynomial of degree \(d\) governed by the loop-closure condition \(\kappa\); an infinite-dimensional state makes the series genuinely infinite, and \(F\) is reached only approximately, by a Chebyshev polynomial whose degree is set by the tolerance \(\varepsilon\).

The hierarchy is strict (\(\text{poly}\subset\text{rational}\subset\text{analytic}\)): in the univariate case a nilpotent state of dimension \(N\) realizes polynomials of degree at most \(N\), while for several variables it is the schedule depth, not the bond dimension, that caps the total degree; there is no rung below polynomial or between the rungs.
Arithmetic on realizable functions---sum, product, and composition---stays within these three regimes; inversion stays within them when the inverse exists (the rational matrix case is closed under inversion where the determinant is nonzero, not because matrix functions form a field).
We claim no finer algebraic structure, only that whatever function we set out to compute lands in one of the regimes.

The colligation is only the classical route by which a function enters the functional MPO; what the implementation actually builds is an FMP that approximates \(F\). Its sizes are set by the requested term structure, not by the colligation's state dimension: the selector has dimension \(T\), the number of terms in the word sum, and the remaining bond dimensions are those of the schedule construction of Sec.~\ref{subsec:multivariate}. For an approximated function the degree is fixed by the fit tolerance, not by the realization rank.

\subsection{Lossless packing and the dual}
\label{subsec:packing}

The colligation is the transfer function of a classical linear system, with \(S_j\) the state transition, \(B_j\) the input couplings (not the Kubo data operator \(B\) of Sec.~\ref{sec:lanes}), \(C\) the output map, and \(D\) the feedthrough (the state matrix is written \(S\) here, since \(A\) is reserved for the arguments).
Realization theory packs the blocks as \(\bigl(\begin{smallmatrix} D & C \\ B & S \end{smallmatrix}\bigr)\); for conservative (lossless) systems the packing can be chosen unitary, and the transfer function is then a contraction as a consequence~\cite{Hanzon_2006}.
In the multivariate colligation the unitary packing is a direct sum over the letters,
\[
U = \bigoplus_j
\begin{pmatrix}
S_j & B_j \\
C & D
\end{pmatrix},
\]
one unitary block per letter, with \(C\) and \(D\) shared across the letters; a construction acting on letter \(j\) consults only that block.

The same packing yields the dual function for free: swapping \(S\leftrightarrow B\) and \(C\leftrightarrow D\) inside \(F\) mirrors it term by term, and unitarity of the packing pairs the two as \(F^{\dagger} F + G^{\dagger} G = I\), so the dual needs no separate construction. The identity follows from the block-swap symmetry of the packing, which pairs the two at the existence level; \(F\) itself is neither square nor unitary in general.

\subsection{Embedding into an MPO}

The colligation is embedded as a matrix product operator whose site tensor carries
\(
(\text{state\_in},\, z_1,\dots,z_m,\, \text{state\_out})
\).
This \emph{colligation} MPO has bond dimension equal to the McMillan degree \(r\) and arity equal to the number of variables; the MPO that the implementation builds is the \emph{schedule} MPO of Sec.~\ref{subsec:multivariate}, which replaces the state bond by a strand structure and is the object whose bond the cost claims refer to.
The univariate accumulator is the \(m=1\) case (a one-dimensional transfer chain), worked out concretely as the helix in Sec.~\ref{subsec:univariate}; the multivariate case has a site tensor of rank \(m+2\).
The boundaries are the input map \(B\) (data \(\to\) state) and the output map \(C\) (state \(\to\) data); these are partial isometries~\cite{Alpay_2016}, so a rectangular \(F\) is handled natively, with the transform/extraction distinction of Sec.~\ref{sec:fbe} carried by the boundary geometry.
The realization is a classical, contractible tensor network; only the argument block encodings are quantum, and the network is compiled to a circuit by the tensor-network-to-block-encoding construction of Ref.~\cite{Issel2026TNBE}.
On the data-loading side, an MPO realization admits a per-tensor unitary dilation into a block encoding with bounded ancilla~\cite{Nibbi2023}; for exact coherent multiplication of \(K\) block encodings, \(\lceil\log_2 K\rceil\) ancillae are optimal, a tight bound saturated by the Low--Wiebe compression gadget~\cite{Vasconcelos2025}.

\subsection{Slot-filling}

Each slot is filled with a block encoding of the corresponding argument operator \(A_i\), with dimension matching enforced at the slot (every word must contract, and the boundaries must agree).
The post-selected registers are projected and the output read off.
The result realizes \(F(A_1,\dots,A_m)/\alpha\) for any operator tuple whose dimensions contract along every word and at both boundaries; the scale \(\alpha\) and the post-selection weight are inherited from the argument encodings and the alignment quality, not generated by the realization.
The output is a function of the spectral values if and only if the filled arguments are spectrally aligned (Sec.~\ref{sec:alignment}); absent alignment the realization is still a well-defined operator function of the tuple, but basis-dependent rather than spectral.

\subsection{The univariate case: the helix}
\label{subsec:univariate}

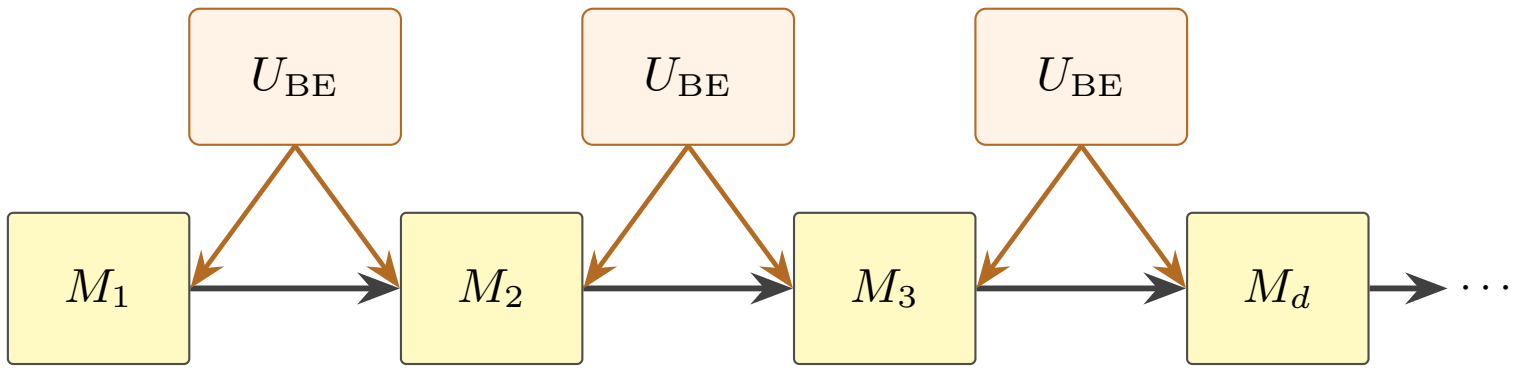
\begin{figure}[ht]
\centering
\begin{tikzpicture}[every node/.style={font=\footnotesize, inner sep=2pt},
  mpo node/.style={draw=black!70, rectangle, rounded corners=1pt,
    minimum width=12mm, minimum height=10mm, fill=BEmat, inner sep=1pt, font=\small},
  be node/.style={draw=BEcoreA!70!black, rounded corners=2pt,
    minimum width=14mm, minimum height=9mm, fill=BEcoreA!12, inner sep=2pt, font=\small},
  dataleg/.style={-Stealth, line width=0.9pt, draw=BEcoreA!70!black},
  progleg/.style={-Stealth, line width=1.1pt, draw=black!75}]
  \node[mpo node] (M1) at (0,0)    {$M_1$};
  \node[mpo node] (M2) at (2.6,0)  {$M_2$};
  \node[mpo node] (M3) at (5.2,0)  {$M_3$};
  \node[mpo node] (M4) at (7.8,0)  {$M_d$};
  \node[font=\footnotesize] (Md) at (9.2,0) {$\cdots$};
  \draw[progleg] (M1) -- (M2);
  \draw[progleg] (M2) -- (M3);
  \draw[progleg] (M3) -- (M4);
  \draw[progleg] (M4) -- (Md);
  \node[be node] (U1) at ($(M1.east)!0.5!(M2.west) + (0,1.4)$) {$U_{\rm BE}$};
  \node[be node] (U2) at ($(M2.east)!0.5!(M3.west) + (0,1.4)$) {$U_{\rm BE}$};
  \node[be node] (U3) at ($(M3.east)!0.5!(M4.west) + (0,1.4)$) {$U_{\rm BE}$};
  \draw[dataleg] (U1.south) -- (M1.east);
  \draw[dataleg] (U1.south) -- (M2.west);
  \draw[dataleg] (U2.south) -- (M2.east);
  \draw[dataleg] (U2.south) -- (M3.west);
  \draw[dataleg] (U3.south) -- (M3.east);
  \draw[dataleg] (U3.south) -- (M4.west);
  \node[anchor=west, align=left] at (0,-1.7)
    {\textbf{MPO backbone} (\(M_k\), composite bond): program coherence, accumulates \(P_k A^k\)};
  \node[anchor=west, align=left] at (0,-2.3)
    {\textbf{\(U_{\rm BE}\) boxes}: the argument block encoding, re-uploaded at every bond};
\end{tikzpicture}
\caption{The helix realization of the univariate polynomial \(P(z)=\sum_k P_k z^k\).
The argument block encoding \(U_{\rm BE}\) is re-uploaded at every bond (applying \(A\) to the data half), and the functional layers \(M_k\) form the MPO backbone on the composite \([{\rm data};{\rm acc}]\) bond, each adding one term \(P_k A^k\) to the accumulator.
The chain contracts to \(P(A)\).}
\label{fig:helix}
\end{figure}

For a single variable the colligation is
\(
F(z)=D+C\,(I-zS)^{-1}\,zB
\).
The resolvent is the Neumann series \((I-zS)^{-1}=\sum_{k\ge 0}(zS)^k\); for a polynomial of degree \(d\) the state \(S\) is nilpotent (\(S^d=0\)), the series terminates, and writing \(P(z)=\sum_{k=0}^d P_k z^k\) the realization reduces to the finite sum \(P(A)=\sum_{k=0}^d P_k A^k\).
This is the univariate \emph{operator transformation}: one operator in, one out.
The sum is embedded as the \emph{helix}: a one-dimensional transfer chain on a composite bond \([{\rm data};{\rm acc}]\) of dimension \(2n\) (data \(n\), accumulator \(n\); for matrix-valued coefficients \(P_k\in\C^{r\times r}\) the accumulator widens to \(nr\)),
\[
L \;-\; (U_{\rm BE},M_1) \;-\; (U_{\rm BE},M_2) \;-\; \cdots \;-\; (U_{\rm BE},M_d) \;-\; R,
\]
with the argument block encoding \(U_{\rm BE}\) re-uploaded at every bond and the functional layers \(M_k\) forming the MPO backbone (Fig.~\ref{fig:helix}).
The layers, as block maps on \([{\rm data};{\rm acc}]\), are
\[
U_{\rm BE}=\begin{pmatrix} A & 0 \\ 0 & I \end{pmatrix},\qquad
M_k=\begin{pmatrix} I & 0 \\ P_k & I \end{pmatrix},\qquad
L:\,v\mapsto\begin{pmatrix} v \\ P_0 v \end{pmatrix},\qquad
R:\,\begin{pmatrix} d \\ a \end{pmatrix}\mapsto a,
\]
where \(U_{\rm BE}\) applies the argument to the data half and passes the accumulator, and \(M_k\) passes the data and adds \(P_k\cdot{\rm data}\) to the accumulator.
After the \(k\)-th pair the data half carries \(A^k v\) and the accumulator carries \(\sum_{j=0}^{k}P_j A^j v\); at the end (\(k=d\)) the accumulator holds \(P(A)v\), so the chain contracts to \(P(A)\).

\(U_{\rm BE}\) is a block encoding of \(A\) re-uploaded at each bond, so each application contributes the argument scale \(1/\alpha\); the post-selected corner realizes \(P(A)/\alpha_{\rm eff}\), with \(\alpha_{\rm eff}\) collecting the argument-encoding scales (Sec.~\ref{sec:universality}).
The construction's structure is independent of this bookkeeping.

The resolvent is a Neumann \emph{sum}, not a product.
A fixed-depth \emph{product} of layers \(\prod_k(I+zS_k)\) expands to a sum over subsets and weights each \(z^k\) by a binomial coefficient \(\binom{d}{k}\), not the plain geometric series; such a chain realizes a binomial-smoothed polynomial, not \(P\).
The accumulator bond is what makes the sum literal: each \(M_k\) \emph{adds} one term \(P_k A^k\) rather than the layers multiplying.
The composite bond is forced, not a convenience: \(M_k\) couples \({\rm data}_{\rm in}\to{\rm acc}_{\rm out}\) through its off-diagonal \(P_k\) block, so the data and accumulator legs are not independent and the bond cannot be split into two bonds of dimension \(n\); it is one bond of dimension \(2n\).

Alignment is automatic for a single normal variable (one shared spectral basis), so the univariate case is the clean instance of the pipeline, not a separate primitive.
For a unitary \(A\) the argument is already unitary and the realization is the ordinary eigenvalue transform.

\subsection{The multivariate case: the schedule MPO}
\label{subsec:multivariate}

For \(m\ge2\) variables the colligation has \(m\) state matrices \(S_i\) and the expansion of the resolvent is a sum over \emph{words} in the noncommuting variables---this is where the functional calculus proper begins, beyond the univariate operator transformation.
The decisive feature is that \emph{non-prefix} word sets---for instance \(\{AB,BA\}\)---are realizable here, unlike the univariate prefix-chain (Horner) accumulator whose monomials must form a single prefix chain.

Writing the polynomial as a sum over words, \(F=\sum_w M_w\,w\), the helix lifts directly to a multivariate MPO once a \emph{schedule}---a common supersequence of the words---is fixed.
The composite bond widens to \([{\rm source}(v);\,{\rm strand}_1;\dots;{\rm strand}_k;\,{\rm acc}]\), where the source carries a frozen copy of the input \(v\), the strands are the currently-active words (started but not completed), and the accumulator is the running sum.
Each site applies one scheduled variable \(A_{s_t}\): every strand whose next symbol is \(s_t\) advances (\(A_{s_t}\)) or, on completion, taps \(M_w A_{s_t}\) into the accumulator; the remaining strands pass through unchanged; words are injected lazily from the source when their first symbol is first scheduled.
Because the source is frozen, every strand is rooted at the clean input and variables never compound on a dirty leg---the failure mode of a naive single-strand lift, where \(z_1+z_2\) would compound to \(A+BA\) instead of \(A+B\).
The chain contracts to \(\sum_w M_w(A_{w_p}\cdots A_{w_1})v\), with \(M_w\) the ordered product of the branch's transition tensors; the univariate helix is the one-word, one-letter special case (the schedule is the word itself and no fork occurs).

The routing is a fixed unitary, not an adaptive choice: each site is a controlled select on the strand register that advances exactly the strands whose next symbol is the scheduled one while the rest pass through, a constant-size gadget per site.
Its total depth is therefore \(\bigO{|{\rm schedule}|}\), the site count of the MPO, and its control cost is \(\lceil\log_2 K\rceil\) qubits for \(K\) simultaneously live strands; neither grows with the number of lanes.

There is no separate input or output operator: the input is expanded into the word-strand register by state preparation (a free isometric embedding), the MPO does the routing and, between each adjacent pair of letters, applies the transition tensor that carries the branch's coefficient (with \(D\) as the empty-word term), and post-selection reduces the merged output back to the original space.
Post-selection is performed by projection in the tensor-network setting and returns exactly the intended operator; the per-branch coefficients may be left as one dilation at the readout or absorbed in pieces via canonical form, and the reduction itself is a measurement, not a factored operator.
In the colligation MPO the bond is the state dimension \(r\) (the McMillan degree); Schmidt compression and canonical-form QR absorption of the realized \(M_w\) reduce it toward the minimal realization---this is the classical preprocessing that pays for the \(r\)-dimensional walk, not a circuit cost.
The schedule MPO instead carries the strand structure just described. The frozen source and the accumulator are constant; each strand carries a data band padded to a common width---the largest dimension among the inputs and outputs of all arguments---so that a strand can carry whichever argument is scheduled next, and the number of strands is the frontier width. This padding is a property of the construction, not a separate assumption.

The schedule is the only genuinely multivariate choice, and it trades off against resources: \emph{depth}\(=|{\rm schedule}|\) (one site per scheduled symbol) and \emph{bond}\(=\)the maximum frontier width (strands simultaneously active) together with this padded data band.
Any common supersequence yields an exact MPO; minimizing depth is the shortest-common-supersequence problem, NP-hard over a \(\ge2\)-letter alphabet, with a standard greedy \(2\)-approximation (pairwise max-overlap merge) as the practical default.
For example, the words \(\{AAAA, BAAA\}\) schedule as \(BAAAA\) (depth~5, not~8): the differentiating symbol is placed so both runs of \(A\) fit around it.

The schedule MPO uses only square sites---it reuses the univariate per-site dilation and routing unchanged---at the price of no prefix sharing: words sharing a prefix re-walk it on independent strands, so its bond is the frontier width together with the shared data band, and its depth is the schedule length.
Branching over shared prefixes instead trades depth for fork/merge primitives and a wider bond; that prefix-sharing layout is exact as well, but the schedule MPO is the live construction (Sec.~\ref{subsec:spacetime}).

\subsection{A space variant: prefixes in space}
\label{subsec:spacetime}

The schedule MPO lays the word sum out in \emph{time}: it walks a common supersequence of the words, one site per scheduled symbol, and re-walks shared prefixes on independent strands.
The complementary layout puts shared prefixes in \emph{space}, trading layers for width; the same trade is likely available more generally, but we do not rely on it here.

The far end of the width axis is the prefix trie of the word set: words that share a prefix compute it once, with data flowing root-to-leaves, the accumulator returning leaves-to-root, and one \(M_w\)-layer per node.
A node whose prefix \(\pi\) is a word adds \(M_\pi\cdot(\text{data})\) to the accumulator; an internal node then forks the data to one child per distinct next symbol, each child applying its letter and recursing; leaves discard their data after contributing; each parent merges its children's accumulators with its own contribution.
Fork and merge are the whole structural difference.
Two words that share a prefix and then diverge require the data leg to carry both continuations, which one strand cannot; the path must branch (a copy map \(\delta\)), and dually the \(K\) leaf contributions must sum at the parent (an adder \(\Sigma\)).
The result is a tree, not a chain; it collapses to the schedule MPO precisely when no prefix branching occurs---a single word, or a word set forming one prefix chain, including the univariate case.
Any tree serializes back to a one-dimensional MPO whose bond carries the trie frontier: bond dimension is the maximum trie width and depth the schedule length, so the schedule MPO and the trie are the time and space extremes of one trade-off, and a hybrid that branches over the heaviest shared prefixes interpolates between them.

The construction is not restricted to words.
A word is a linear expression, and the same node types carry arbitrary parenthesization and shared subexpressions: fork is fan-out at a shared node and merge is the sum of the branches, so an expression DAG lays out the same way.
In a contractible tensor network both node types are free---a copy index and a sum index---and the cost quoted above appears only when the network is compiled to a circuit; this suggests that the trade is available at the tensor-network level as well, widening the network while it is implemented rather than fixing its shape at construction.
Both endpoints are exact; the schedule MPO remains the construction the reference implementation verifies.

\section{The word-sum calculus and its spectral specialization}
\label{sec:alignment}

The base layer of the framework is the word-sum calculus: a realization computes a sum over words in the argument operators, defined for any tuple whose dimensions contract along every word and at both boundaries.
This section states that calculus, then identifies its spectral specialization: when the data collapse to commuting (or simultaneously block-diagonalizable) values, the word sum becomes a function of the spectral values---alignment is exactly the local form of this commuting collapse.
The general calculus needs no such collapse; it is defined for any tuple whose dimensions contract along every word and at both boundaries.

\subsection{The word-sum calculus}

A multivariate realization
\(
F=D+C(I-\sum_i z_i S_i)^{-1}(\sum_i z_i B_i)
\)
expands, by the Neumann series of the resolvent, into a sum over \emph{words} in the noncommuting variables.
Slot-filling with argument operators \(A_1,\dots,A_m\) gives
\[
F(A_1,\dots,A_m)\;\approx\;\sum_{w} M_w\,(A_{w_k}\cdots A_{w_1}),
\]
where the sum ranges over supported words, the monomials \(w=A_{w_k}\cdots A_{w_1}\) are free multivariate monomials with independent coefficients \(M_w\), fixed by the function's realization as the ordered product of the transition tensors along the monomial's route, and \(D\) is the empty-word (constant) term.
Nothing constrains the coefficients: the monomials are free (noncommuting) objects with independent values, and the coefficients are noncommuting maps, not scalars. Terms therefore need not combine even when they carry the same monomial---already for a single variable, \(A X B\) and \(C X D\) do not in general merge into one term---and only special algebraic properties, which the general setting does not impose, would force a merge. The FMP accordingly keeps a bin per word.
The approximation sign is the truncation of Sec.~\ref{sec:realization}: rank cut on the Hankel, degree cut on the series; for a polynomial \(F\) the equality is exact.
The word sum is defined whenever the dimensions contract along every word and at the boundaries---no normality, commutation, or shared basis is required.

Two features distinguish this from classical matrix algebra.
First, the operators are never multiplied: each word \(A_{w_k}\cdots A_{w_1}\) is composed by sequential \emph{application} on the quantum register, one block-encoding query per symbol, so an \(n\times n\) matrix product that would cost \(\bigO{n^3}\) classically is realized at unit cost per symbol, touching the operator only through its unitary action.
Second, the costs split cleanly: the classical realization (building the MPO, fixing the \(M_w\) and the schedule) depends on the target function alone; the quantum runtime (the queries) depends on the data alone; the two never compound.

\subsection{Implementation: the word sum as an MPO}
\label{subsec:mpo}

The word sum is implemented directly as a matrix product operator, not as a sandwich of boundary operators: the input is expanded into the word-strand register, the MPO routes each scheduled letter to the strands whose word needs it next and taps its coefficient on completion, and post-selection reduces the merged output (Sec.~\ref{subsec:multivariate}).
The MPO is the whole construction; post-selection is performed by projection in the tensor-network setting and returns exactly the intended operator, and the per-branch coefficients may be left as one dilation at the readout or absorbed in pieces via canonical form.
The word form is forced by the Neumann expansion of \((I-\sum_i z_i S_i)^{-1}\); it reaches every analytic-in-the-operator-tuple function after truncation, and analyticity is the genuine ceiling in expressibility.

\subsection{Spectral alignment: the block-diagonalizing specialization}
\label{subsec:align-def}

The output of the calculus is, in general, an operator function of the tuple---basis-dependent.
It becomes a function of the \emph{spectral values} alone under spectral alignment, the condition under which the word sum block-diagonalizes: aligned arguments behave, at every junction in the support, as if they shared a spectral basis, so the noncommutative word sum collapses to a commutative function of the spectra.

Spectral alignment is closely related to commutation---in the normal case the two coincide---but it is strictly weaker.
The difference is locality: commutation demands a single shared eigenbasis on the whole space, including between arguments that never meet; spectral alignment asks only that, at each junction where two argument blocks actually meet in the realization's support, the touching block structures agree, up to the bounded degenerate-subspace gauge.
It therefore persists outside the normal and pseudo-normal regimes.

Write each factor in SVD (singular value decomposition) form \(X=U_X \Sigma_X V_X^\dagger\), with \(\Sigma_X\) diagonal (the singular values) and \(U_X,V_X\) unitary.
At a junction of two factors \(X,Y\) the touching sides meet in
\[
V_X^\dagger U_Y = D,
\]
a diagonal unitary (up to an absorbable global phase).
The junction is \emph{clean} when this holds: the product is a single SVD operator \(U_X(\Sigma_X \Sigma_Y)V_Y^\dagger\).
But clean is not enough: if \(D\) carries data-dependent phases, the product still depends on the relative bases, not on the spectra alone.
The target is \emph{precise alignment}: \(D=I\), so that the junction contributes only spectral values.
A residual \(D\neq I\) is still acceptable when its phases can be absorbed at \emph{constant} cost: either they are fixed (data-independent, e.g.\ a Hadamard layer or a qubit reordering), or they are data-dependent, in which case they cannot be absorbed on \(A\) alone and the junction is not aligned within the calculus on \(A\) (Sec.~\ref{subsec:reach}).
When singular values are degenerate, the natural gauge is block-unitary on each degenerate subspace rather than per-mode phases; an \(\varepsilon\)-version allows small leakage between approximately degenerate clusters, the regime in which block-wise spectral transforms are stable.
The realization's \emph{support} is the set of junctions that actually occur in the word expansion: consecutive variable applications within each term, every junction along each supported word, and the input and output boundaries \(B_i\) and \(C\).

\begin{definition}[Spectral alignment]
\label{def:aligned}
The arguments are \emph{spectrally aligned} if, at every junction in the support of the realization, the touching block structures coincide precisely---base agreement with any residual diagonal phase absorbable at constant cost (fixed-phase adapter) or, for data-dependent phases, outside reach on the operator itself (Sec.~\ref{subsec:reach})---up to the bounded (degenerate-subspace) gauge inside exactly (or \(\varepsilon\)-) degenerate subspaces.
Equivalently, each junction is cleanly product-form \emph{and} its residual \(D\) is either \(I\) or constant-cost-absorbable.
\end{definition}

For normal arguments every touching side is the identity in the shared eigenbasis, so the junctions are clean; precise alignment then reduces to whether any residual eigenvalue phase is constant-cost-absorbable, and is automatic when those phases are fixed or zero.

\subsection{The if-and-only-if}

\begin{theorem}[Spectral alignment iff]
\label{thm:align-iff}
The realization realizes \(F(A_1,\dots,A_m)\) as a function of the spectral values alone---independent of the relative bases of the arguments, the word sum block-diagonalizing to a direct sum over the spectral values---if and only if the arguments are spectrally aligned at every junction in the support of the realization, and the outside (loop-closure) condition holds.
\end{theorem}

\emph{Necessity.}
The function \(F\) acts only on the diagonal structure and does not touch off-diagonal blocks.
A misaligned junction injects off-block mass that \(F\) is structurally blind to; an accidental cancellation would come from a special data tuple, not from \(F\), and varying one operator breaks it.
A misaligned junction therefore leaves the output dependent on the relative bases, and if the outside condition fails the resolvent does not close on the spectral blocks.

\emph{Sufficiency.}
When every junction in the support is aligned, the touching blocks share a frame up to the degenerate-subspace gauge, so the word sum block-diagonalizes and each word reduces to scalar reasoning on the spectral values, summand by summand; junctions outside the support are irrelevant.
This settles the polynomial (open-chain) case directly.
For rational and analytic \(F\) the realization is a truncated Neumann series---a polynomial---so the same argument applies; the loop-closure condition \(\kappa=1/\min_\lambda|q(\lambda)|\) of Sec.~\ref{sec:realization} governs where the cut must live, not a separate circuit primitive.

\subsection{The commuting case and qubitization}

For normal arguments, commuting gives a shared eigenbasis, so every junction is clean with \(D\) diagonal in that basis.
Precise alignment additionally needs the residual \(D\) absorbable at constant cost: fixed or zero relative eigenvalue phases are removed by an adapter, while data-dependent ones leave the junction unaligned on the operator itself (Sec.~\ref{subsec:reach}).
Commutation is thus the eigenbasis-coincidence part of alignment, not the whole of it.
The pair underlying qubitization, \((A,A^\dagger)\), is spectrally self-aligned in both directions, which forces the transform to be a function of the singular values.

\subsection{The block-diagonal specialization and efficiency}
\label{subsec:block}

The scalar spectral values are the minimal direct-sum terms.
A normal operator decomposes as \(A=V\bigl(\bigoplus_k E_k\bigr)V^\dagger\); the scalar case is \(E_k=\lambda_k\), and larger blocks are degenerate eigenspaces or block structures the data admits, on which the realization runs in parallel via the unitary \(V\), with no cross-terms by alignment:
\(
p(A)=V\bigl(\bigoplus_k p(E_k)\bigr)V^\dagger
\).
The spectral specialization is the \(D=1\) instance of this block-level realization.

Efficiency enters here.
An arbitrary matrix-valued \(F\) on full-Hilbert-space-sized operators has coefficients \(M_w\in\C^{N\times N}\), one per retained word, so specifying it outright costs \(\Theta(TN^2)\) classical parameters; with \(N=2^n\) that is exponential in the qubit count.
The realization never forms that object.
What it holds is the requested term structure: \(D\) the largest direct-term block and \(T\) the number of terms, so about \(D\cdot T\) dense entries and \(\log(D\cdot T)\) qubits of classical storage, embedded through a selector with one gadget per term rather than re-derived as a full \(N\times N\) coefficient array.
The operative question is therefore constructibility, and it transfers cleanly: if the word sum itself can be held---its coefficients, its schedule, its canonical form---the functional block encoding can be built from it, the selector and the per-term dilations adding nothing that grows with \(N\).
Efficiency is thus a structural condition, jointly on the data (a direct-sum decomposition with manageable block size \(D\)) and on the function (its term count \(T\) and canonical-form residue).
The basis change \(V\) must be unitary---a unitary conjugation is native, a non-unitary similarity \(A=SJS^{-1}\) is not---which is the reach boundary of Sec.~\ref{subsec:reach} seen from the efficiency side.

\paragraph{The approximation layer.}
When the coefficient sequence is known, the realization is built directly as an MPO from the coefficient tensors, and compression is circuit optimization.
When \(F\) is accessible only as an oracle, the functional MPO can be learned as one tensor over its data and parameter legs---fiber queries set the parameters and read the data-leg response---by standard tensor-approximation methods (TT-cross, alternating least squares), with the truncation error global rather than accumulated across coefficients.
The route is efficient in the structured-oracle regime, where each probe costs \(\mathrm{poly}(n)\) rather than \(\Theta(N^2)\); if no efficient classical tensor approximation exists, the framework inherits that hardness rather than escaping it.

\section{The direct-sum view: lanes, eigenvalues, and singular values}
\label{sec:lanes}

The calculus so far processes operators by applying them on the quantum register.
This section develops the structural picture underneath: processing acts lane-wise along a direct-sum register, and the regimes the literature treats separately---eigenvalue transforms, singular-value transforms, and the generic case---differ in what the lanes carry rather than in the operation applied to them: eigenvalue processing is the scalar \(1\times1\) case, singular values are the modulus terms obtained by fixing patterns in the function, and block-valued terms are the generic case.
The view is also constructive: the register threads the slots as an identity wire, so everything in this section is available with no change to the machinery of Sec.~\ref{sec:realization}.

\subsection{Registered presentations}
\label{subsec:lanes-defs}

\begin{definition}[Registered operator]
\label{def:registered}
Fix a register \(\C^N\) and call \(\mathcal K\cong\C^d\) the face space.
An operator \(X\) on \(\C^N\otimes\mathcal K\) is \emph{registered} if
\[
X=\sum_{k=0}^{N-1}\ket{k}\!\bra{k}\otimes X_k
\]
for operators \(X_k\) on \(\mathcal K\), called its \emph{direct terms}.
A registered tuple shares one register across its entries.
\end{definition}

The lanes of the register are the summands of the direct sum, and \(X_k\) is the content lane \(k\) carries.
Two regimes matter.
In the scalar regime \(d=1\), each direct term \(X_k=\lambda_k\) is a scalar.
In the block regime, the \(X_k\) are genuine matrices.
Registered data arises without effort: a block-diagonal array loaded densely splits into face and register digits at load time, and a plain datum \(B\) is the registered datum with all lanes equal.\footnote{The symbol \(B\) also denotes the circuit query \(B_j\) of Sec.~\ref{sec:fbe} and the colligation input map of Sec.~\ref{subsec:packing}; the Kubo data operator here is a different object.}
The calculus never separates these cases---equal and distinct lane content are the same object until a measurement asks.

\begin{proposition}[Lane-wise evaluation]
\label{prop:lane-wise}
Let \(X^{(1)},\dots,X^{(m)}\) be a registered tuple with common register \(\C^N\) and direct terms \(X^{(i)}_k\), and let the word sum \(F=\sum_w M_w\,(A_{w_k}\cdots A_{w_1})\) be filled with this tuple.
Then
\[
F=\sum_{k=0}^{N-1}\ket{k}\!\bra{k}\otimes F_k
,\qquad
F_k=\sum_w M_w\,\bigl(X^{(w_k)}_k\cdots X^{(w_1)}_k\bigr)
,
\]
the same word sum evaluated on the content of lane \(k\), with the coefficients \(M_w\) shared by all lanes.
\end{proposition}

\begin{proof}
Registered operators with a common register multiply lane-wise, since
\(
\bigl(\sum_k\ket{k}\!\bra{k}\otimes X_k\bigr)\bigl(\sum_l\ket{l}\!\bra{l}\otimes Y_l\bigr)=\sum_k\ket{k}\!\bra{k}\otimes X_kY_k
\)
by orthogonality of the register projectors.
The letters of a word are thus evaluated on one lane each.
The coefficients \(M_w\) act on the face and boundary spaces and carry the register identity, so they multiply every lane's content by the same factor.
Summing over words assembles \(F_k\) lane by lane.
\end{proof}

\paragraph{Cost is lane-blind.}
In the realization of Sec.~\ref{sec:realization}, materializing the register changes nothing in the schedule: the register is an identity wire threading the slots.
The number of letters applied, the selector structure, and the post-selection weight are those of the register-free construction.
The lane count \(N\) enters only through \(\lceil\log_2 N\rceil\) wire qubits per side; no scheduled gate touches the register.

\subsection{Scalar lanes I: eigenvalues}
\label{subsec:lanes-eig}

Let \(A\) be normal with spectral decomposition \(A=\sum_i\lambda_i\Pi_i\).
In the eigenbasis, \(A\) is a registered operator: the register runs over the eigenspaces, and lane \(i\) carries \(\lambda_i\) (one-dimensional eigenspaces) or \(\lambda_i I_{r_i}\) (degenerate case, a block lane of the simplest kind).
The eigenvalues are simply the scalar direct terms of this presentation.
By Prop.~\ref{prop:lane-wise}, a single-variable word sum evaluates lane \(i\) to the ordinary functional calculus \(F(\lambda_i)\), and the word sum realizes the eigenvalue transform \(F(A)=\sum_i F(\lambda_i)\Pi_i\).
With a unitary argument the eigenvalues are phases on the circle, giving QEVT~\cite{LuLiuLin}; the processing alternation of QSP is the rank-one face of the same reduction, and generalized QSP's flexible families are the univariate word maps in this silhouette~\cite{Motlagh_2024}.
The degenerate case deserves the register reading: a degenerate eigenspace is a lane with matrix content, and nontrivial block content is exactly the generic regime of Sec.~\ref{subsec:lanes-block}.

\subsection{Scalar lanes II: singular values}
\label{subsec:lanes-sv}

For a generic non-normal operator the eigenvalues are out of unitary reach, while the singular values are the reach ceiling (Sec.~\ref{subsec:reach}).
The direct-sum view exhibits the two regimes as one operation one dilation apart.

\begin{proposition}[Singular values as dilation eigenvalues]
\label{prop:sv-as-ev}
Let \(A=U\Sigma V^{\dagger}\) with \(\Sigma=\operatorname{diag}(s_1,\dots,s_n)\), and let
\[
D_A=\begin{bmatrix}0&A^{\dagger}\\A&0\end{bmatrix}
\]
be the Hermitian two-sided dilation.
Then
\[
D_A=\bigl(V\oplus U\bigr)
\Bigl(\bigoplus_i
\begin{bmatrix}0&s_i\\s_i&0\end{bmatrix}\Bigr)
\bigl(V\oplus U\bigr)^{\dagger}.
\]
The dilation is a registered operator whose lane \(i\) carries the \(2\times2\) block \(\left(\begin{smallmatrix}0&s_i\\s_i&0\end{smallmatrix}\right)\), a content with scalar spectrum \(\{+s_i,-s_i\}\).
\end{proposition}

\begin{proof}
Multiply out the claimed factorization using \(A^{\dagger}=V\Sigma U^{\dagger}\).
The block-diagonal middle term acts on the paired basis \(\{\ket{1,i},\ket{2,i}\}\) as \(\left(\begin{smallmatrix}0&s_i\\s_i&0\end{smallmatrix}\right)\), which is the stated direct sum.
A Hadamard-type rotation of each block diagonalizes it to \(\operatorname{diag}(s_i,-s_i)\).
\end{proof}

Two consequences follow.
First, the forced alternation of QSVT is a diagonalization instrument, not an overhead.
Alternating \(A\) with its mirror aligns the two half-sides of the \(2\times2\) lane content, and the aligned pair surfaces its \(\pm\) spectrum: the odd/even parity split of QSVT is that selection, and the alternation of the special case is this alignment (Sec.~\ref{sec:special}).
The general calculus does not force the pattern: it admits arbitrary word maps on the singular values the alignment exposes, of which the parity-constrained scalar polynomials of QSVT are one word restriction.
Second, the dilation is the controlled form the literature accesses: a controlled version of the two access patterns of \(A\), whose register lanes carry one singular pair each.
In this reading there is no additional theorem to state beyond Prop.~\ref{prop:lane-wise}: which presentation the data affords is a property of the data---the operator's own spectral register when \(A\) is normal, always the dilation's singular register---and the reach boundary calibrates the difference (Sec.~\ref{subsec:reach}).

\subsection{Block lanes: generic direct terms}
\label{subsec:lanes-block}

Nothing in Prop.~\ref{prop:lane-wise} requires scalar content.
The strictly new regime begins when the direct terms are genuine matrices, and it arrives structurally, not by fiat:
a family of operators loaded as one block-diagonal datum; a degenerate spectral block whose internal structure is not split into one-dimensional eigenspaces; the \(2\times2\) lanes of Sec.~\ref{subsec:lanes-sv} viewed at block level.
For block content the data block decomposes into direct terms that are fed into the FMP, the enumerating dimension is carried along as the register, which rides as an identity wire, and the same schedule evaluates the word sum on all lanes simultaneously; the schedule, the query count, and the post-selection weight do not depend on the lane count \(N\).
This is where the quantum parallelism of the construction sits: it comes from the direct-sum decomposition of the data, not from a separate parallelization routine, and the sum structure simply does not bound the cost. QSVT and its relatives are the smallest instances of the same effect, the scalar and two-lane silhouettes of it.

Three uses make the regime concrete.
\begin{itemize}
\item Batched transforms: one schedule for a loaded family, amortizing the classical realization across all members of the family.
\item Degenerate-spectral processing: transforming a degenerate eigenspace as a matrix-valued direct term rather than collapsing it into equal scalar lanes.
\item Relational pipelines: genuinely multivariate word maps, such as operator-interleaved resolvent products, scheduled once and evaluated on a family of shifted data in superposition.
\end{itemize}

\subsection{A relational pipeline: batched Kubo correlators}
\label{subsec:lanes-kubo}

The third use above is concrete in the Kubo correlator
\[
K(A) \;=\; g^{+}(A)\,B\,g^{-}(A),
\qquad
g^{\pm}(x) \;=\; \frac{1}{\pm 1.6\,\mathrm{i} - x},
\]
an operator-interleaved resolvent product: genuinely multivariate, no forced alternation, no word restriction.
Both resolvents admit Chebyshev fits on \([-1,1]\) to tolerance \(10^{-9}\) at degree 16, with coefficients bounded by \(0.625\); truncating the fits turns \(K\) into a word sum in two letters, over the words \(A^{p}BA^{q}\) carrying the product of the two truncated coefficients---nine words at \(p,q\le2\), sixteen at \(p,q\le3\), one schedule for the whole family.
The datum is a normalized two-qubit transverse-field Ising \(H\), spectrum in \([-1/2, 1/2]\), \(B\) the normalized transverse-field operator, and the family shifts \(H\) to \(H+sI\) for shifts spread evenly over \([-0.35, 0.35]\), every shifted spectrum within \(|x|\le0.85\), inside the fit domain.
Loading the shifted family as one block-diagonal registered datum, with \(B\) the plain datum riding every lane equal, gives the setting of Prop.~\ref{prop:lane-wise}: one mounted word sum, and lane \(k\) reads the same words on the content \(H+s_{k}I\), the coefficients shared across lanes---the family evaluated in superposition, schedule, query count, and post-selection weight lane-blind.

Three objects enter every measurement, all residuals Frobenius norms \(\|\cdot\|_{F}\): the value the pipeline delivers, \(R\); the exactly-evaluated word sum \(W\), an independent floating-point evaluation of the truncated series computed without the implementation; and the exact correlator \(E\), from the eigendecomposition of the shifted datum.
The truncation \(\|W-E\|_{F}\) is the tail of the declared words; the realization residual \(\|R-W\|_{F}\) measures what the realization adds on top; the total \(\|R-E\|_{F}\) is what arrives.

On a plain datum the pipeline is exact to machine precision: at nine words the realization residual is \(1.9\times10^{-14}\) against a truncation of \(2.3\times10^{-2}\); at sixteen words, \(3.2\times10^{-14}\) against \(1.4\times10^{-2}\); in both cases the total equals the truncation up to the realization residual.

\begin{table}[t]
\centering
\caption{One mounted word sum, plain datum to sixty-four shifted lanes. The realization residual never exceeds \(5.2\times10^{-13}\); the delivered error is the truncation.}
\label{tab:kubo}
\begin{tabular}{lrrrrr}
\toprule
case & words & sites & entries & worst \(\|R-W\|_{F}\) & worst \(\|W-E\|_{F}\) \\
\midrule
plain datum & 9 & 46 & 1598 & \(1.9\times10^{-14}\) & \(2.3\times10^{-2}\) \\
plain datum & 16 & 66 & 3382 & \(3.2\times10^{-14}\) & \(1.4\times10^{-2}\) \\
2 lanes & 16 & 95 & 3543 & \(4.9\times10^{-14}\) & \(6.3\times10^{-2}\) \\
6 lanes & 16 & 95 & 4215 & \(9.9\times10^{-14}\) & \(6.3\times10^{-2}\) \\
8 lanes & 16 & 95 & 4803 & \(6.2\times10^{-14}\) & \(6.3\times10^{-2}\) \\
64 lanes & 16 & 95 & 95523 & \(5.2\times10^{-13}\) & \(6.3\times10^{-2}\) \\
\bottomrule
\end{tabular}
\end{table}

Table~\ref{tab:kubo} carries the batched family: sixteen words mount at every lane count, and the mounted pipeline holds 95 tensor sites at \(N=2,6,8\), and \(64\) alike, while the stored entries grow with the loaded content, from 3543 to 95523---the shifted family stored densely, its cost linear in the lane count, with the word sum never learning the lane count.
The realization residual stays at or below \(5.2\times10^{-13}\) at every lane count, without monotone trend and more than ten orders of magnitude below the truncation it rides, and every row delivers total \(=\) truncation up to the residual.
The truncation is governed by the shift alone: monotone in \(|s|\) within each grid, \(1.6\), \(3.3\), \(6.3\) at \(|s|=0.07, 0.21, 0.35\) on six lanes and \(1.5\), \(2.4\), \(4.0\), \(6.3\) at \(|s|=0.05, 0.15, 0.25, 0.35\) on eight, in units of \(10^{-2}\), against \(1.4\times10^{-2}\) for the unshifted member---while the degree-16 fits themselves sit at \(10^{-9}\), so the growth is the tail of the declared words, not the fit.
Lane counts up to \(N=64\) were checked, at the tabulated counts and others. The table is one deterministic run of one build (NumPy 2.5.5, CPython 3.14.10), with no random stage and repeated runs returning the same digits; the per-shift ladder is truncation data independent of the implementation.

\subsection{Synthesis: one operation, four presentations}

\begin{table}[t]
\centering
\caption{The calculus acts lane-wise; the regimes differ only in what the lanes carry. LCU abbreviates linear combination of unitaries.}
\label{tab:lanes}
\begin{tabular}{llll}
\toprule
presentation & direct terms & case & recovers \\
\midrule
spectral register & \(\lambda_i\), scalar & eigenvalue processing & QEVT \\
two-sided dilation & \(\pm s_i\), \(2\times2\) blocks & singular-value processing & QSP, QSVT \\
select register & loaded terms, scalar weights & data loading (empty domain) & LCU \\
block register & \(X_k\), matrix content & generic case & this work \\
\bottomrule
\end{tabular}
\end{table}

Table~\ref{tab:lanes} compresses the view.
The three first rows are the historical stations, recovered as input fixings and word restrictions (Sec.~\ref{sec:special}); the last row is the generic case, and the rest of the paper treats it as the primary object rather than an afterthought.

\section{Special cases: QSP, QEVT, and QSVT}
\label{sec:special}

QSP, QEVT, and QSVT are the single-variable special cases of the framework, distinguished by their selector and slot choices and by which spectral values they address~\cite{LuLiuLin}.
Each arises as the spectral specialization of the functional calculus (Sec.~\ref{sec:alignment}) under the corresponding input fixing: the unified view reduces each to an instance of the realization of Sec.~\ref{sec:realization} with automatic alignment.

\subsection{The three reductions}

\paragraph{QEVT (unitary input).}
When the argument \(A=U\) is unitary, the realization is the ordinary eigenvalue transform \(p(U)\) on the eigenphases.
This is the single-variable case with a unitary argument; alignment is automatic.

\paragraph{QSVT (singular values).}
For a general \(A\), applying the realization to the positive normal operator \(|A|=\sqrt{A^\dagger A}\) realizes singular-value transformation.
As a multivariate realization, QSVT is the \((A,A^\dagger)\) case with a fixed application pattern (alternating \(A\) and \(A^\dagger\)); this is a restricted multivariate instance, self-aligned because \(A^\dagger A\) is Hermitian.
The alternating products reduce to functions of the singular values: \(AA^\dagger=U\Sigma^2 U^\dagger\) and \(A^\dagger A=V\Sigma^2 V^\dagger\), so the realization reaches polynomials in \(\Sigma\) on the singular values, with the standard odd/even parity split that QSVT inhabits.
This is the instance that attains the singular-value reach ceiling for a generic non-normal operator (Sec.~\ref{subsec:reach}).

\paragraph{QSP.}
The scalar signal-processing core is the rank-one (\(r=1\)) instance of the same realization; its phase sequence is the scalar form of the classical realization parameters, computed from the target polynomial alone, in the regime of generalized quantum signal processing~\cite{Motlagh_2024}.

\subsection{Composability}

Because a functional block encoding always exposes a unitary (the realization is embedded in a unitary dilation), its output feeds back as the input to another slot.
This resolves the unitary-input restriction of pure QEVT, whose output \(p(U)\) is a nonunitary contraction that does not directly qualify as a new QEVT input: at the level of functional block encodings it does.
Iterated spectral transforms therefore compose without leaving the framework.

\subsection{The reach boundary: recovering QSVT and its reach ceiling}
\label{subsec:reach}

The functional calculus computes polynomials in whatever operator fills its slots, and the QSVT recovery above is the load-bearing instance of what that buys and what it does not.
A constant-polynomial realization does not extract a basis object from its argument: as a matrix polynomial it evaluates to \(P_0\otimes I\) on output\(\otimes\)data (the constant term), so a basis-dependent object such as the polar phase \(W=UV^\dagger\) is not a polynomial in \(A\) at all---indeed \(W\) does not commute with \(A\) for generic non-normal \(A\), whereas every polynomial in \(A\) does.
Data-dependent residual phases at a junction are therefore not absorbable within the calculus on the given operator; reaching the corresponding basis object requires operating on a different operator.

The canonical instance is a Halmos dilation of \(A\): a unitary block encoding whose controlled action supplies the two access patterns, and whose off-diagonal blocks carry the basis choices; the general construction of a block encoding from explicit tensor-network data is the subject of Ref.~\cite{Issel2026TNBE}.
In the corresponding basis it block-diagonalizes into a direct sum of \(2\times2\) reflections, one per singular value---the structure that QSVT and generalized quantum signal processing operate on---so basis-dependent quantities such as \(W\) are polynomials in the dilation, not in \(A\).
Choosing the right operator to be a polynomial in is the content of the reach boundary; the calculus itself is unchanged.

Two-sided unitary equivalence (\(A=U \Sigma V^\dagger\)) places only the singular values on the diagonal, never the eigenvalues, for generic non-normal \(A\): two matrices are two-sided unitarily equivalent if and only if they have the same singular values, so no choice of \(U,V\) places the eigenvalues of a generic non-normal operator on a diagonal.
The singular-value transform, attained by the \((A,A^\dagger)\) realization above, is therefore the most general spectral processing of a generic non-normal operator available in a unitary framework.
Reaching the eigenvalues of a generic non-normal operator requires a non-unitary similarity (the Jordan form, \(A=S J S^{-1}\)), with an unavoidable condition-number cost, outside a unitary framework.
The middle tier is the \emph{pseudo-normal} class, where the Schur form \(A=Q T Q^\dagger\) is triangular with \(T=D+N\), \(N\) strictly upper triangular; the eigenvalues are reached for free when the nilpotent \(N\) commutes with the signal (mixes only within a degenerate eigenspace), which contains the normal operators and the defective Jordan blocks.
For generic non-normal operators, eigenvalue processing is out of unitary reach; singular-value processing is the reach ceiling, and QSVT attains it.

This bounds the spectral \emph{reading} of one operator, not the calculus.
For an analytic \(f\) the matrix function is the univariate word sum \(f(X)=\sum_k c_k X^k\) (after truncation), computed on \(X\) directly, normal or not; a target that uses \(X\) and \(X^\dagger\) jointly is a word sum in the pair, which the interface admits as two slots.
What is out of reach is only the basis-dependent object as a function of \(X\) alone.

\section{Computational universality up to post-selection}
\label{sec:universality}

The framework is computationally universal up to post-selection: it reaches \(\mathrm{PostBQP}=\mathrm{PP}\)~\cite{Aaronson2005}.
The unified view sharpens why.

\subsection{Reach}

The realization machinery of Sec.~\ref{sec:realization} realizes every multivariate matrix-valued polynomial exactly and approximates every analytic function by truncation, and the multivariate \((A,A^\dagger)\) realization reaches singular-value processing on a general operator (Sec.~\ref{sec:special}).
Spectral specialization is an input fixing, not a precondition: genuinely noncommutative functions, such as operator-interleaved resolvent products, are reached without it.
Discontinuous spectral functions---projectors, the sign function---are not polynomial-approximable at the discontinuity, so their approximation cost diverges as the spectrum approaches it; the familiar \(\bigO{1/\Delta}\) and \(\kappa\)-type scalings of inversion and filtering are the quantitative shadow of this non-approximability, properties of the function rather than ad hoc bounds.

\subsection{The classical/quantum split}

The realization---the colligation and its MPO---is a classical, contractible object.
The block encodings hold the incontractible quantum data: the operator in superposition, possibly entangled with a state.
If the block encodings could be contracted into the MPO classically, \(F(A)\ket{\psi}\) would be computable classically and the relevant class would collapse to \(\mathrm P\); the quantum advantage is precisely this split, which realizes the functions on quantum data instead of solving the contraction.

\subsection{Post-selection and classical projection, within the black-box setting}

Post-selection is performed by projection in the tensor-network setting and returns exactly the intended operator; it enters through two coupled knobs:
\begin{itemize}
\item the block-encoding scale \(\alpha\), which recovers the encoded operator from its block encoding (Sec.~\ref{sec:fbe}); for an LCU encoding of a \(k\)-local \(H=\sum_j c_j V_j\) it is \(\alpha=\sum_j|c_j|\), polynomial in the input size;
\item the post-selection probability \(p\), the measurement that reduces the merged word-strand output back to the original space.
\end{itemize}
They are not independent: the scale fixes which operator the network is read as acting on, and post-selection keeps the output in that operator's space.
Projecting the network onto the operators removes the artefacts of the construction: it keeps exactly the component that acts on the operators and discards the rest, so the projection is exact and loses nothing we care about; the post-selection measurement is the quantum counterpart of that projection.

\paragraph{The post-selection weight is an invariant of the function.}
Bring the MPO into canonical form---left/right orthogonal sweeps with the non-unitary residue isolated at the minimal bond.
This canonical form is, up to unitary equivalence, the unique minimal-rank factorization of the realized word sum, and its non-unitary singular values are invariants of the function, not of the implementation; the compression bound and this floor are established in Ref.~\cite{Issel2026SpaceTime}.
Any circuit that realizes the same word sum from the realized coefficients and the schedule alone is another factorization of the same tensor, so its non-unitary residue is at least the minimal one; the construction's post-selection weight, once canonically compressed, therefore meets the floor.
The statement applies to a requested word sum of small support; a function without small support is first approximated by one at the declared tolerance, and the accounting holds for the approximant.

\paragraph{The scope of the comparison.}
The floor holds among circuits that treat the argument operators as black-box block encodings and realize the word sum from the realized coefficients and the schedule alone.
The access model is black-box in the tensor-network setting: when the arguments are supplied as explicit tensor networks, their controlled block encodings are constructed classically---at the cost of that construction, possibly inefficiently---so control is not an additional oracle assumption. When only an uncontrolled block encoding is supplied, the controlled version must be assumed as part of the interface, as in the standard QSVT setting; without it the model is not black-box.
A circuit given the operators' parameters in advance and optimized against them---a bespoke factoring of the tuple, a shorter non-MPO schedule, additional information about the operators---may save ancillas or improve the post-selection, but not the expressible class; that is a different problem, with the parameters known rather than oracular.

\paragraph{Bad post-selection is intrinsic, not a deficit.}
If a function's realized coefficient tensor has large non-unitary content, no black-box circuit can compute it with less post-selection, because that non-unitarity \emph{is} the function's content---what distinguishes the output from a unitary.
With post-selection free the framework reaches \(\mathrm{PostBQP}=\mathrm{PP}\)~\cite{Aaronson2005}; removing it costs amplitude amplification at \(\bigO{1/\sqrt{p}}\) repetitions.
The practical cost is governed by an amplitude-estimation floor: reading \(s\) bits of a spectral estimate by tomography needs \(\bigO{2^s}\) repetitions per result, so post-selection inflates this to \(\bigO{2^s/p}\).
Efficient computation therefore needs both \(\alpha\) and \(1/p\) small, which generically does not hold; the knobs can trade for each other, but not without bound.

\paragraph{The two efficiency axes are joint.}
The runtime costs above (\(\alpha\) and \(p\)) are one axis; the realization tractability of Sec.~\ref{subsec:block} (the block dimension \(D\)) is the other.
They must both hold: \(D\) small enough that the realization is tractable, \emph{and} \(\alpha, p\) controlled enough that the quantum runtime is efficient.
Neither suffices alone---a tractable realization with bad post-selection is unusable, and a good runtime on a realization exponential in the qubit count never gets built.

\subsection{The adiabatic reduction}

The concrete universality instance reduces adiabatic computation to the framework.
Given a \(k\)-local Hamiltonian \(H\) with spectrum in \([L,U]\) and spectral gap \(\Delta\) around a target energy, rescale into \([-1,1]\), build an LCU block encoding \(U\) of the rescaled operator, and apply a filter of degree
\[
d=\bigO{\Delta^{-1}\log(1/\varepsilon)}
\]
using \(\bigO d\) calls to \(U\) to project onto the low-energy subspace~\cite{Lin2019}.
A binary search for the ground energy to resolution \(\eta=\Theta(\Delta)\) costs \(\bigO{d\,\log((U-L)/\eta)}\) block-encoding calls in total.
Since the adiabatic model is polynomial-time equivalent to the circuit model~\cite{Aharonov2004}, this makes the framework universal for \(\mathrm{BQP}\) up to post-selection.
The success probability on an initial state \(\ket{\psi_0}\) scales as the squared overlap of the filter output with the low-energy subspace, bounded by \((r/N)\,\alpha^{-2}+\bigO{\varepsilon}\) in the worst case (\(N\) the Hilbert-space dimension, \(r\) the rank of the ground subspace); for the Hermitian data of this reduction alignment is automatic, so the post-selection knob reduces to \(\alpha\) and the amplification cost above.
It is that \(\bigO{2^s/p}\) estimate-and-amplify floor, with \(\alpha\) and \(p\) as the two trading knobs, that separates ``universal in principle'' from ``useful in practice.''

\section{Tightness: the selector shrinks to what was asked}
\label{sec:tightness}

A generic framework is usually suspected of paying for breadth somewhere, and the suspicion lands on the selector.
Here it does not.
The realization is manufactured from the requested word sum's own term structure, and compression to canonical form (Sec.~\ref{sec:universality}) strips the selector cable to exactly that structure; the selector-compression and post-selection bounds are those of Ref.~\cite{Issel2026SpaceTime}.
The post-selection weight was shown there to meet the invariant floor of the realized function; the selector dimensions obey the same discipline.

\paragraph{The accounting.}
The schedule's selector cable carries the coefficient structure: its bond dimensions count, site by site, how many distinct coefficient branches the requested word sum actually distinguishes (Sec.~\ref{subsec:multivariate}).
Canonical-form compression merges branches with compatible support and then orthogonalizes, so the compressed cable is, up to unitary equivalence, a minimal factorization of the requested coefficient tensor.
Nothing outside the request remains in the cable.
When the request has no small support, it is first approximated by one at the declared tolerance, and the accounting applies to the approximant.

\paragraph{Specializations.}
\begin{itemize}
\item Univariate of degree \(d\): the compressed schedule applies the argument \(d\) times---exactly the interleaving length that QSP and QSVT prove tight for that degree, and the degree bound is the word sum's own, not an overhead.
\item \(T\)-term loading, the empty-domain case: the select register has dimension \(T\), and the post-selection weight is the combination weight \(\alpha=\sum_j|c_j|\), matching the invariant floor.
\item Scalar lanes: on a spectral or dilation presentation, the lane-wise reduction of Sec.~\ref{sec:lanes} turns the compressed univariate word into the special-purpose interleaving, whose phase sequence is the scalar form of the same classical realization parameters (Sec.~\ref{sec:special}); no additional selection overhead enters.
\end{itemize}

\paragraph{In one line.}
The selector dimensions and the post-selection weight are invariants of the requested function's compressed factorization; the query count is a \(\Theta\) quantity---the shortest common supersequence of the requested words, fixed up to the schedule's greedy factor of two, not an invariant of the function. Specialized, the general machinery is the special-purpose construction up to the residue.

\section{Discussion}
\label{sec:discussion}

\subsection{What the unification buys}

The whole framework follows from one generalization: a block encoding that takes arguments.
The constant (data) encoding is the empty-domain case; composition is slot-filling with dimension matching; rectangular transforms and the transform/extraction boundary distinction are native; and the realization turns any multivariate matrix-valued function into a functional block encoding via a classical colligation embedded in an MPO.
The base layer is the word-sum calculus---a sum over words in the argument operators, computed by application rather than by classical matrix product, defined for any dimension-matching tuple---realized exactly for every multivariate matrix-valued polynomial and by truncation for analytic functions.
Spectral computing (QSP, QEVT, QSVT) is the commutative specialization under which the arguments are spectrally aligned and the word sum block-diagonalizes to a function of the spectral values per direct-sum term; spectral alignment is the only genuine restriction on the spectral reading (Sec.~\ref{sec:alignment}).
A single cost decomposition results: classical preprocessing to build the realization, depending on the target function; a quantum pass of argument queries, depending on the data; and a post-selection weight governed by the inherited scale \(\alpha\) and the function's intrinsic canonical-form residue (Sec.~\ref{sec:universality}).

\subsection{Positioning}

The framework specializes, not supersedes.
For unitary input the realization is the ordinary eigenvalue transform (QEVT); for the positive normal operator \(|A|\) the spectral variable is real and it is QSVT~\cite{Gilyen2019, LowC19, Martyn2021}.
The realization-theory backbone---colligation, McMillan degree, the Neumann-series hierarchy of regimes---draws on the standard operator-theoretic realization of Schur-class and rational matrix functions~\cite{FoiasFrazho, BallGohbergRodman}; the contribution here is the unified interface that makes these classical objects compose as functional block encodings, and the demotion of spectral processing from foundation to specialization.
The reach boundary (Sec.~\ref{subsec:reach}) marks the edge of the basis-dependent spectral reading, and the post-selection weight is the function's intrinsic canonical-form residue, which canonical compression reaches exactly within the black-box setting (Sec.~\ref{sec:universality}).

\subsection{Limitations}

\begin{enumerate}
\item \textbf{Post-selection is real.}
The computational ceiling \(\mathrm{PostBQP}=\mathrm{PP}\) is reached only when post-selection is free; without a guaranteed polynomial overlap or efficient amplitude amplification, the practical gain is bounded at quadratic over random guessing.
The weight is the function's intrinsic canonical-form residue, so a function with large non-unitary content cannot be had cheaply from black-box access.
\item \textbf{The classical realization is a dense object.}
The coefficients \(M_w\) are \(N\times N\), one per retained word, so specifying an arbitrary matrix-valued \(F\) costs \(\Theta(N^2)\) parameters per word; building the realization is feasible only when the data admit a direct-sum decomposition with manageable block size \(D\) (Sec.~\ref{subsec:block}), or when the function is reached through the structured-oracle approximation layer.
The framework localizes this cost in the classical preprocessing; it does not remove it.
\item \textbf{Conditioning.}
The loop-closure degree \(\kappa=1/\min_\lambda|q(\lambda)|\) and the condition number of a non-normal similarity \(A=SJS^{-1}\) (Sec.~\ref{subsec:reach}) are real costs: near the contractive boundary or for an ill-conditioned argument the required degree, the coefficient magnitudes, and the post-selection weight all degrade even where the function is analytic.
The framework localizes this cost in the classical realization and the post-selection weight; it does not remove it.
\end{enumerate}

Three further boundaries are often read as limits of the approach; they are not.
Alignment is not a cost of the interface: the calculus is defined without it, and with the slot isometries fixed at fill time the post-selection already selects away the components that would violate it, so a misaligned junction is paid in post-selection weight, not in correctness.
Eigenvalue processing of a single non-normal operator is not needed: for analytic \(f\), \(f(X)=\sum_k c_k X^k\) is the univariate word sum on \(X\) directly, and a target that uses \(X\) and \(X^\dagger\) jointly is a word sum in the pair, which the interface admits as two slots; the reach boundary bounds only what can be read off \(X\) alone as a spectral function (Sec.~\ref{subsec:reach}).
Non-analytic targets lie outside every finite-depth black-box construction, not this one in particular.

\subsection{Future work}

Three threads are immediate.
Characterizing when the realization's MPO has low effective bond dimension would turn the worst-case width bound into a measured one on structured Hamiltonians.
Extending the alignment story beyond the pseudo-normal tier, where the condition-number cost of non-unitary inversion reappears, is the open boundary between the unitary reach and the inversion-based eigenvalue processors.
And a quantitative theory of which target functions are well-conditioned as block encodings, and how to regularize those near the contractive boundary, would turn the conditioning caveat above into a usable compiler rule.

\printbibliography

@article{LowC19,
  author    = {Guang Hao Low and Isaac L. Chuang},
  title     = {Hamiltonian Simulation by Qubitization},
  journal   = {Quantum},
  volume    = {3},
  pages     = {163},
  year      = {2019},
  doi       = {10.22331/Q-2019-07-12-163}
}

@article{Martyn2021,
  author    = {John M. Martyn and Zane M. Rossi and Andrew K. Tan and Isaac L. Chuang},
  title     = {Grand Unification of Quantum Algorithms},
  journal   = {PRX Quantum},
  volume    = {2},
  number    = {4},
  pages     = {040203},
  year      = {2021},
  doi       = {10.1103/PRXQuantum.2.040203}
}

@inproceedings{Aharonov2004,
  author    = {Dorit Aharonov and Wim van Dam and Julia Kempe and Zeph Landau and Seth Lloyd and Oded Regev},
  title     = {Adiabatic Quantum Computation is Equivalent to Standard Quantum Computation},
  booktitle = {45th Annual IEEE Symposium on Foundations of Computer Science (FOCS)},
  pages     = {42--51},
  year      = {2004},
  publisher = {IEEE},
  doi       = {10.1109/FOCS.2004.8}
}

@book{FoiasFrazho,
  author    = {Ciprian Foias and Arthur E. Frazho},
  title     = {The Commutant Lifting Approach to Interpolation Problems},
  series    = {Operator Theory: Advances and Applications},
  volume    = {44},
  publisher = {Birkh\"auser Basel},
  year      = {1990},
  doi       = {10.1007/978-3-0348-7712-1},
  isbn      = {9783034877121}
}

@book{BallGohbergRodman,
  author    = {Joseph A. Ball and Israel Gohberg and Leiba Rodman},
  title     = {Interpolation of Rational Matrix Functions},
  series    = {Operator Theory: Advances and Applications},
  volume    = {45},
  publisher = {Birkh\"auser Basel},
  year      = {1990},
  doi       = {10.1007/978-3-0348-7709-1},
  isbn      = {9783034877091}
}

@article{Nibbi2023,
  author    = {Martina Nibbi and Christian B. Mendl},
  title     = {Block encoding of matrix product operators},
  journal   = {Physical Review A},
  volume    = {110},
  number    = {4},
  pages     = {042427},
  year      = {2024},
  doi       = {10.1103/PhysRevA.110.042427}
}

@article{LuLiuLin,
  author    = {Xi Lu and Yuan Liu and Hongwei Lin},
  title     = {Quantum Signal Processing and Quantum Singular Value
                  Transformation on {U(N)}},
  journal   = {Quantum},
  volume    = {10},
  pages     = {2048},
  year      = {2026},
  doi       = {10.22331/Q-2026-03-27-2048},
  eprint    = {2408.01439},
  archiveprefix = {arXiv},
  primaryclass  = {quant-ph}
}

@article{Lin2019,
  author    = {Lin Lin and Yu Tong},
  title     = {Optimal polynomial based quantum eigenstate filtering with
                  application to solving quantum linear systems},
  journal   = {Quantum},
  volume    = {4},
  pages     = {361},
  year      = {2020},
  doi       = {10.22331/Q-2020-11-11-361}
}

@misc{Gilyen2019,
  author       = {Andr\'as Gily\'en and Yuan Su and Guang Hao Low and Nathan Wiebe and Aram W. Harrow},
  title        = {Quantum singular value transformation and beyond:
                  exponential improvements for quantum matrix arithmetics},
  year         = {2018},
  eprint       = {1806.01838},
  archiveprefix= {arXiv},
  note         = {Published at STOC 2019; arXiv preprint form}
}

@misc{Vasconcelos2025,
  author       = {Francisca Vasconcelos and Andr\'as Gily\'en},
  title        = {Methods for Reducing Ancilla-Overhead in Block Encodings},
  year         = {2025},
  eprint       = {2507.07900},
  archiveprefix= {arXiv},
  note         = {Proves $\lceil \log_2 K\rceil$ ancilla lower bound (tight) for
                  exact coherent multiplication of $K$ block encodings, via
                  Hilbert-space dimension counting; saturated by the Low--Wiebe
                  compression gadget. arXiv preprint.}
}

@article{Motlagh_2024,
  author  = {Motlagh, Danial and Wiebe, Nathan},
  title   = {Generalized Quantum Signal Processing},
  journal = {PRX Quantum},
  volume  = {5},
  number  = {2},
  pages   = {020368},
  year    = {2024},
  doi     = {10.1103/prxquantum.5.020368},
  eprint  = {2308.01501},
  archiveprefix = {arXiv},
  primaryclass = {quant-ph}
}

@misc{Aaronson2005,
  author       = {Scott Aaronson},
  title        = {Quantum Computing, Postselection, and Probabilistic
                  Polynomial-Time},
  year         = {2004},
  eprint       = {quant-ph/0412187},
  archiveprefix= {arXiv},
  note         = {Published in Proc.\ Roy.\ Soc.\ A 461 (2005); arXiv preprint form}
}

@article{Alpay_2016,
  author  = {Alpay, Daniel and Jorgensen, Palle and Lewkowicz, Izchak},
  title   = {Characterizations of rectangular (para)-unitary rational functions},
  journal = {Opuscula Mathematica},
  volume  = {36},
  number  = {6},
  pages   = {695},
  year    = {2016},
  doi     = {10.7494/opmath.2016.36.6.695},
  eprint  = {1410.0280},
  archiveprefix = {arXiv},
  primaryclass = {math.CV}
}

@article{Hanzon_2006,
  author  = {Hanzon, Bernard and Olivi, Martine and Peeters, Ralf L.M.},
  title   = {Balanced realizations of discrete-time stable all-pass systems and the tangential Schur algorithm},
  journal = {Linear Algebra and its Applications},
  volume  = {418},
  number  = {2-3},
  pages   = {793--820},
  year    = {2006},
  doi     = {10.1016/j.laa.2006.03.027}
}

@article{Rossi_2022,
  title = {Multivariable quantum signal processing (M-QSP): prophecies of the two-headed oracle},
  volume = {6},
  ISSN = {2521-327X},
  url = {http://dx.doi.org/10.22331/q-2022-09-20-811},
  DOI = {10.22331/q-2022-09-20-811},
  journal = {Quantum},
  publisher = {Verein zur Forderung des Open Access Publizierens in den Quantenwissenschaften},
  author = {Rossi, Zane M. and Chuang, Isaac L.},
  year = {2022},
  month = {Sept},
  pages = {811}
}

@misc{Issel2026TNBE,
  author = {Sebastian Issel},
  title = {Tensor Networks as an Explicit Interface for Quantum Block-Encodings},
  year = {2025},
  eprint = {2510.00935},
  archiveprefix = {arXiv},
  primaryclass = {quant-ph}
}

@misc{Issel2026SpaceTime,
  author = {Sebastian Issel},
  title = {Trading Memory for Depth: Tight Bounds for {LCU} Block-Encodings},
  year = {2026},
  eprint = {2611.15229},
  archiveprefix = {arXiv},
  primaryclass = {quant-ph}
}

\end{document}